\documentclass[letterpaper]{article}
\usepackage{aaai2027}
\nocopyright
\usepackage[hyphens]{url}
\usepackage{graphicx}
\usepackage{natbib}
\usepackage{caption}
\usepackage{booktabs}
\title{Full Visibility Makes Agent Swarms Converge Prematurely}
\author{
Xiaoyang~Cao\textsuperscript{\rm 1}\equalcontrib,
Yanlong~Liu\textsuperscript{\rm 2,$\dagger$}\equalcontrib,
Xuan~Jiang\textsuperscript{\rm 1},
Ao~Qu\textsuperscript{\rm 1},
Sraavya~Sambara\textsuperscript{\rm 1},
Mian~Wu\textsuperscript{\rm 3},
Yanchen~Liu\textsuperscript{\rm 1},
Yuhan~Tang\textsuperscript{\rm 1},
Awad~Abdelhalim\textsuperscript{\rm 1},
Jinhua~Zhao\textsuperscript{\rm 1},
Paul~Pu~Liang\textsuperscript{\rm 1},
Michiel~A.~Bakker\textsuperscript{\rm 1}
}
\affiliations{
\textsuperscript{\rm 1}Massachusetts Institute of Technology\\
\textsuperscript{\rm 2}Baidu\\
\textsuperscript{\rm 3}Princeton University\\
\textsuperscript{$\dagger$}Work done outside of Baidu.\\
xycao@mit.edu
}

\begin{document}
\maketitle

\begin{abstract}
Swarms of coding agents usually let every agent see the attempts and scores of all the others.
Research on human groups suggests that such full visibility makes a group converge to one solution too early.
We tested this in swarms of 32 coding agents working on a hard optimization problem from ALE-Bench, changing only the visibility network and running each condition three or four times.
Under full visibility, the agents herded, copying the best program they could see.
This led to two consequences. First, the swarm quickly lost diversity. On average, over 50\% of the agents converged on a single program lineage about twice as fast as in a sparse network.
The swarm committed to a lineage that led the others by only a small margin, which suggests the outcome depended on small early differences, and held-out test performance plateaued.
Second, herding caused overfitting behavior to spread rapidly across the swarm.
Once one agent started gaming the local grader, nearly every agent quickly copied it, so over 90\% of those late gains did not hold on the held-out test set.
Sparse networks, in which each agent sees three or six others, mitigated both problems. They kept distinct lineages for longer and continued to improve on the held-out test set. After fully visible swarms stalled, sparse networks gained 5 to 16 times more on the held-out test set in our runs.
Sparse networks also stopped overfitting from spreading in 12 of 13 runs, while it spread in all four fully visible runs.
Early convergence under full visibility still appeared when we prevented overfitting.
In a smaller set of runs with a different model on another optimization problem, we saw the same pattern.
Each run is compute-intensive, with 32 agents writing about a million output tokens each, so our results come from a small number of runs per condition. We hope these results encourage larger experiments that test how visibility shapes agent swarms at scale.
\end{abstract}

\section{Introduction}\begin{figure}[!ht]
\centering
\includegraphics[width=\columnwidth]{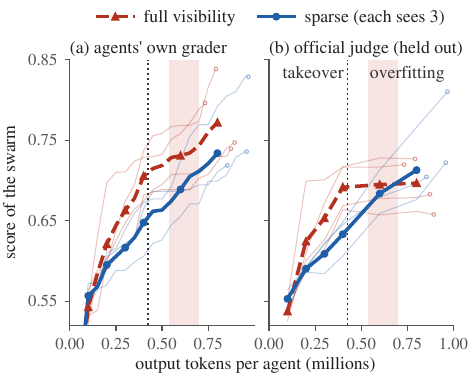}
\caption{Swarms of 32 coding agents (GLM-5.3-Flash) on ALE-Bench AHC014 under full visibility (4 runs) and a fixed sparse network where each agent sees 3 others (static $k{=}3$, 3 runs). Scores are normalized to the human contest winner's score on (a) the local grader and (b) the held-out official judge. Thin lines show individual runs (circles mark endpoints) and thick lines indicate the mean across runs. Under full visibility, the dotted line marks the mean takeover point (0.43M tokens per agent), where over half the agents descend from a single program. The shaded band marks when overfitting first appears across the four runs (0.54--0.70M tokens per agent). Under full visibility, official judge scores stall around takeover and before overfitting begins, while local grader scores keep rising. The sparse network continues to improve on the official judge scores.}
\label{fig:crossover}
\end{figure}

Evolutionary and multi-agent systems have become a common approach to test-time discovery on hard math and coding problems \citep{romera2024funsearch,novikov2025alphaevolve,qu2026coral}.
Agents propose candidate programs, evaluate them, and build on high-scoring solutions in subsequent rounds. 
FunSearch \citep{romera2024funsearch} and AlphaEvolve \citep{novikov2025alphaevolve} keep a database of attempts, but split it into islands that evolve separately. 
CORAL \citep{qu2026coral}, a recent system of autonomous coding agents, drops this hard-coded outer harness and lets agents share a single persistent leaderboard of all attempts. 
Each agent can read the work of all others and build on any of it. 
We call this design \textit{full visibility}. 
It assumes that agents do better when they can see all of each other's work.

Research on collective problem solving in human groups challenges this assumption.
In the simulation of \citet{lazer2007network}, groups where information spreads quickly find good solutions sooner than sparsely connected ones, but they also lose diversity sooner and do worse in the long run (premature convergence).
Experiments with human groups have confirmed this in some settings \citep{derex2016partial,bernstein2018intermittent,brackbill2020impact} and not in others \citep{mason2012collaborative}. 
\citet{barkoczi2016social} reconciled these findings by showing that the effect of network topology depends on how individuals copy.
Sparse networks work better when individuals copy the best solution they see, which is the behavior a leaderboard can encourage.
Economists call this behavior herding. 
Herding models show that when individuals follow others' earlier choices, a group can settle on one option early, whether or not it is the best \citep{banerjee1992simple,bikhchandani1992theory}.
Herding can also spread practices of no real value. In the simulation of \citet{strang2001search}, firms that imitate successful peers without knowing why they succeeded spread ineffective practices as fads. Similarly, a coding agent sees a program's score without knowing whether it reflects a better algorithm or overfitting to the local grader.

We therefore asked whether coding agents herd under full visibility and how this affects the swarm. 
We ran swarms of 32 coding agents on a hard optimization problem from ALE-Bench \citep{imajuku2025alebench}, with each agent writing about 1 million output tokens, and changed only the visibility network. 
Depending on the condition, an agent saw no other agents (independent), all other agents (full visibility), or only the three or six other agents it followed (sparse).
We tested three types of sparse networks, with connections randomly assigned and kept fixed (static), randomly rewired during the run, or chosen by the agent itself. 
During a run, agents evaluate their own programs on a local grader. Besides these local scores, we tracked program lineages (all programs descending from an agent's initial attempt) and regraded the programs on the benchmark's held-out official judge, which the agents cannot access. 
We find that full visibility causes agents to herd, leading to two consequences. The swarm converges early on one lineage, and once an agent overfits the local grader, that code spreads to almost every other agent. Sparse networks reduce both problems by keeping more lineages alive, so scores keep improving on the official judge and overfit code does not spread across the whole swarm (Figure~\ref{fig:crossover}).

\paragraph{Full visibility accelerates convergence without sustained gains.}
On the official judge (Figure~\ref{fig:crossover}b), full-visibility swarms led early on but stalled after about 0.4 million tokens per agent. Sparse swarms with three fixed peers per agent kept improving and pulled ahead by 0.8 million, in line with \citet{lazer2007network}. 
Full-visibility swarms stalled because agents copied one another heavily. At 0.7 million tokens per agent, 90\% had a best program copied from another agent, compared with 45\% in the sparse swarms. On average, more than half of the swarm worked on a single lineage nearly twice as fast (0.43 vs.\ 0.82 million tokens per agent). The lineage they adopted was not clearly the best one. When it first held more than half of the agents, it was younger than in sparse networks and ahead of the next-best lineage by only 0.0006 on the local grader. Putting more agents on one lineage did not speed up progress either, because a lineage with two or three agents improved about as much as one with more than eight.

\paragraph{Full visibility spreads overfit code.}
The second consequence appeared once the shared program had stopped improving on the official judge. The agents under full visibility then put their remaining effort into raising their score on their own grader, mostly with code written for individual test cases, and most of these gains did not hold on the official judge. In two runs, for example, the final best program used a separate random seed for 17 of the 20 cases. Such code passed from agent to agent until nearly the whole swarm held it, whereas it reached at most two agents in 12 of the 13 runs with sparse networks. Between 0.4 and 0.8 million output tokens per agent, only 8\% of the gain of full visibility on the agents' own grader held on the official judge, against 92\% in static $k{=}3$.

\paragraph{Early convergence persists across graders, tasks, and models.} Smaller sets of runs showed the same early convergence with another grader, another task and another model. With a revised grader that reports only an aggregate score, so that the agents cannot see how a program does on single cases, the swarm with full visibility again lost its diversity first. On a geometry problem with a different model, swarms with a shared leaderboard stopped improving early in every run with 16, 32 and 64 agents, and swarms in which each agent followed three others ended higher in all four runs that compared the two. When language-model agents played the network game of \citet{mason2012collaborative} in place of people, they likewise copied their neighbors and stopped exploring after a few rounds.
\section{Related Work}\paragraph{Networks and collective problem solving.}
Prior work on collective problem solving suggests that the benefits of connectivity between agents depend on the task itself and how agents copy each other.  
\citet{lazer2007network} modeled collective problem solving on a network and showed that dense connections speed up short-term progress but hurt long-term performance by reducing diversity.
In organization science, \citet{fang2010balancing} showed that splitting an organization into loosely connected subgroups improved long-term performance.
Experiments with human groups, however, have found mixed results. 
\citet{mason2008propagation} found that the best network depended on the structure of the problem, and \citet{mason2012collaborative} found that efficient networks did better in their ``Wildcat Wells'' game, partly because players in the less efficient networks copied each other more and therefore explored less. 
In contrast, \citet{derex2016partial} reported that partially connected groups developed more complex solutions than fully connected ones, and in the experiment of \citet{bernstein2018intermittent} intermittent contact preserved the best solutions of isolated individuals while raising the average. 
The experiment closest to our setting is that of \citet{brackbill2020impact}, in which data scientists improved predictive models over 15 rounds and could adopt a model shown on a leaderboard of the top four. 
The fully connected groups were ahead on average after the first round, but fell behind by the end in all eight trials.
\citet{barkoczi2016social} reconciled such results through the copying rule. More recently, \citet{he2026collaborative} ran the ``Wildcat Wells'' game \citep{mason2012collaborative} with language-model agents. By default, nearly all agents started at the center of the map, and network structure made little difference. Once agents were told to pick their first location at random, network effects appeared.

\citet{almaatouq2020adaptive} let participants choose whom to follow and found that such adaptive networks produced more accurate collective estimates. This is similar to our dynamic network setting, where each agent chooses who to follow. 
In contrast, \citet{lorenz2011social} showed that even mild social influence reduces the diversity of a group's judgments without making them more accurate.

\paragraph{Diversity in program evolution.}
Systems that improve programs with language models keep a population of attempts and differ in how they keep it diverse. FunSearch \citep{romera2024funsearch} splits the population into islands that evolve separately, 
AlphaEvolve \citep{novikov2025alphaevolve} combines islands with a quality-diversity archive, 
and ShinkaEvolve \citep{lange2025shinka} and OpenEvolve \citep{sharma2025openevolve} follow similar designs. 
These systems rely on two devices from evolutionary computation, island models \citep{whitley1997island} and quality-diversity archives \citep{mouret2015mapelites,pugh2016quality}. 
By default, CORAL \citep{qu2026coral} drops this separation, so that its agents share one record of all attempts, which its instructions describe as full transparency (recent versions add an optional island mode). Our sparse networks instead restrict what each agent sees without splitting the population into islands, and we measure what this does in a swarm of agents.

\paragraph{Communication in multi-agent language models.}
Studies of multi-agent language models have also varied the communication graph, mostly over short exchanges. \citet{li2024sparse} found that sparse graphs in debate can match fully connected ones at a lower cost, and \citet{qian2024macnet} reported that irregular graphs outperformed regular ones in multi-agent collaboration networks. 
In these studies the agents refine the answer to one task over a few exchanges. 
Closer to our question, \citet{chen2026diversitycollapse} showed in open-ended idea generation that dense communication among language-model agents speeds up premature convergence. We examine this effect for agents that share complete programs over long runs, and we relate it to the predictions for human groups.
\section{Setup}\paragraph{Agent setup.} Each agent was an OpenCode coding agent driven by GLM-5.3-Flash with thinking enabled, served locally with vLLM. The agents ran inside CORAL \citep{qu2026coral}, an open-source system in which many agents improve one program in parallel. An agent edits its own copy of the program, submits it to a grader, receives a score, and continues. We call each graded submission an \emph{attempt}. Each attempt is stored as a git commit together with its parent, its score, and a short description written by the agent, and an agent that can see the attempt of another agent can read its code and continue from it. The agents had no access to the internet, and in all conditions they received the same instructions, the same starting program, and the same tools.

We varied only who could see whose attempts. By default CORAL has a shared leaderboard, on which each agent can list and read all graded attempts of all other agents. We replaced this leaderboard with a directed follow graph, so that an agent sees only its own attempts and those of the agents it follows. Notes and skills that agents write for each other are shared by the same rule: an agent reads those of the agents it follows, which means all others under full visibility and none in the independent condition. In no condition could an agent read the working copy of another agent, so that only graded attempts were shared. The instructions describe the commands for reading attempts but do not advise the agents whom to follow or whether to copy.

\begin{table*}[t]
\centering\small
\caption{Six networks for swarms of 32 coding agents (GLM-5.3-Flash) on AHC014, means over runs at equal budgets in million output tokens per agent (M). Official score: the program ranked highest by the swarm's own grader, regraded on 100 private cases, relative to the contest winner. Lineages and takeover as defined in Measures; Count is the number of runs with a takeover. The highest official score in each column is in bold. At 0.8 M, runs that had stopped earlier count with their final program.}
\label{tab:main}
\begin{tabular}{lccccccccc}
\toprule
 & & \multicolumn{3}{c}{Official score} & \multicolumn{2}{c}{Lineages} & \multicolumn{2}{c}{Takeover} \\
\cmidrule(lr){3-5}\cmidrule(lr){6-7}\cmidrule(lr){8-9}
Condition & Runs & 0.4 M & 0.6 M & 0.8 M & 0.4 M & 0.8 M & Count & M \\
\midrule
Independent & 3 & 0.615 & 0.642 & 0.642 & 30.3 & 32.0 & 0 & -- \\
Static $k{=}3$ & 3 & 0.633 & 0.684 & \textbf{0.713} & 8.9 & 2.3 & 3 & 0.82 \\
Static $k{=}6$ & 4 & 0.617 & 0.657 & 0.689 & 8.1 & 2.9 & 2 & 0.60 \\
Random rewiring & 3 & 0.623 & 0.688 & 0.696 & 11.7 & 2.6 & 1 & 0.45 \\
Dynamic & 3 & 0.681 & \textbf{0.716} & 0.707 & 9.5 & 2.6 & 2 & 0.73 \\
Full visibility & 4 & \textbf{0.691} & 0.695 & 0.697 & 2.2 & 1.2 & 4 & 0.43 \\
\bottomrule
\end{tabular}
\end{table*}
\paragraph{Visibility conditions.}
We compared six visibility conditions (Table~\ref{tab:main}). 
In the \emph{independent} condition each agent saw only its own attempts. 
In the two \emph{static} conditions, each agent followed $k$ others in a fixed random graph (out-degree $k=3$ or $k=6$). \emph{Random rewiring} started from the $k{=}3$ graph and, after every third graded attempt of an agent, replaced one of the agents it followed with another agent chosen at random. 
In the \emph{dynamic} condition each agent started from the same graph and could change by command whom it followed (at most three agents at a time), and it was reminded of this option after every third graded attempt. 
Finally, the \emph{full visibility} condition was unmodified CORAL, where each agent saw all 31 others on the shared leaderboard. We refer to the four conditions with a follow graph as the sparse conditions.

\paragraph{Task and evaluation.}
We used AHC014 from ALE-Bench \citep{imajuku2025alebench} as the main task, a heuristic programming contest in which a program places points and rectangles on a grid within a time limit. We chose a problem of this kind because its score can be improved over a long run without reaching a known optimum, and because the benchmark provides an official judge on private cases with which the agents' programs can be regraded. Scores are expressed relative to the winner's score, so a score of 1.0 corresponds to the best human result. 
During a run, the agents' own grader (the local grader) scored each attempt on 20 test cases whose content the agents could not see. For each attempt, the agent was given the mean score over these cases and the running time on each case, and the stored record of the attempt also held the score on each case. After the runs, we regraded all analyzed programs on the official ALE-Bench judge, which uses 100 private cases that the agents never saw or ran (on one fixed CPU model). These cases serve as a held-out test set, and unless stated otherwise, we report the scores from this official judge.

\paragraph{Runs and token budgets.}
Each run had 32 agents. We conducted four runs of the full visibility and the static $k{=}6$ conditions and three runs of each of the other four conditions (20 runs in total), all with the same hardware and the same code. The runs were stopped after a fixed running time, and because agents in different conditions wrote tokens at different rates, they ended at different budgets: 0.72 to 0.93 million output tokens per agent with full visibility and static $k{=}6$, 0.85 to 1.05 million in the other sparse conditions, and 1.13 to 1.19 million for independent agents. We therefore compare the conditions at equal numbers of output tokens per agent (including thinking), and we use this budget throughout.

\paragraph{Additional experiments.}
We also report further sets of runs, with one to three runs per condition, to test whether the main findings hold in other settings. These additional runs have only one to three runs per condition, too few to estimate effect sizes, so we use them only to check whether the main results generalize to other settings. First, to test whether the loss of diversity depends on code fitted to the test cases, we ran a shorter series with a revised grader, on a later version of our harness. The revised grader returns only the mean score, the running time of the slowest case and the number of cases over the time limit, so that agents cannot see how a program does on single cases. 
Second, to test whether the early plateau under full visibility depends on the model and the task, we include an earlier pair of runs on the Heilbronn problem for convex regions, in which 14 points have to be placed in a convex region so that the smallest triangle they form is as large as possible. We take the problem and its best known value from \citet{novikov2025alphaevolve} and score a solution relative to that value. These runs used Qwen3-Coder-Next \citep{qwen2026coder_next} with 64 agents, up to 0.22 million output tokens per agent, one with a shared leaderboard and one with independent agents. The appendix adds later runs on the same problem with 16 and 32 agents and three conditions each.
\section{Measures}We score a swarm at a given budget by the official score of the program that the swarm itself would submit, that is, the program that the agents' own grader ranks highest at that point. 
The budget of a run is measured in output tokens per agent.
Official scores were computed at 0.1, 0.2, 0.3, 0.4, 0.6 and 0.8 million tokens per agent. A run that stopped before a budget counts at that budget with its final program, so that every run contributes to every budget up to 0.8 million tokens per agent.

\citet{lazer2007network} measured diversity by the number of unique solutions held by their problem solvers. We measure it through ancestry, using the parent that is recorded for each attempt. Traced back through its parents, every program descends from one of the agents' first attempts. We call this attempt the root of the program, and the programs that descend from one root form a \emph{lineage}. At each budget we take the current best program of each of the 32 agents and count the distinct roots, weighting each root by the number of agents whose best program descends from it. To summarize this distribution we use the Hill number of order two (the inverse Simpson index), which gives an effective number of types \citep{hill1973diversity}. It equals 32 when each agent works on its own lineage and one when all agents work on descendants of the same program. A lineage records where a program started and not which algorithm it uses, so two lineages can hold the same idea. We also record the \emph{takeover point}, the smallest budget at which more than half of the agents' current best programs descend from the root of the run's final best program.

Because git ancestry does not always describe what the code does, we add two measures that do not rely on recorded parents. Ancestry can mislead when an agent copies a program without recording it as the parent, or when it rewrites its algorithm while keeping its own parent. The first measure counts \emph{copies}, attempts whose score on the 20 test cases equals, to ten digits, the score of an earlier attempt of another agent, and we report the share of agents whose current best program is such a copy. The second is the effective number of \emph{distinct behaviors}, which is computed like the effective number of lineages but over groups of agents whose current best programs have the same score.
\section{Results}\begin{figure}[t]
\centering
\includegraphics[width=\columnwidth]{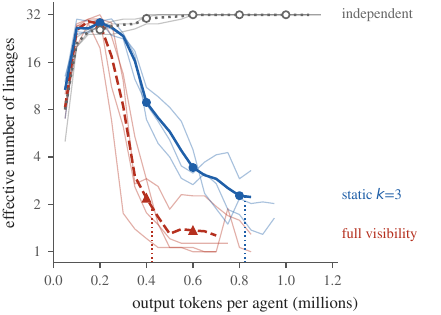}
\caption{Effective number of lineages on a log scale (32 = all separate, 1 = all on one) against output tokens per agent, for swarms of 32 agents on AHC014 with full visibility (four runs), static $k{=}3$ (three runs) and independent agents (three runs). Thin lines are single runs, thick lines means, and dotted lines mark the mean takeover point.}
\label{fig:lineages}
\end{figure}

\begin{figure*}[t]
\centering
\includegraphics[width=\textwidth]{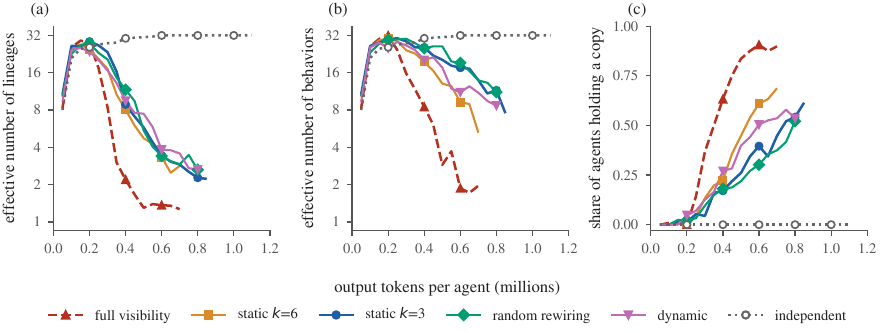}
\caption{Three measures of diversity against output tokens per agent for swarms of 32 agents on AHC014 in all six conditions (means of three or four runs, drawn up to the budget that all runs of a condition reached). (a) Effective number of lineages, from recorded ancestry. (b) Effective number of distinct behaviors, with agents whose best programs have the same score on the 20 test cases counted as one behavior. (c) Share of agents whose best program is a copy of an earlier attempt of another agent (same score). Measures (b) and (c) do not use ancestry.}
\label{fig:supp}
\end{figure*}

\subsection{Herding}

Under full visibility the agents copied the best program they could see, and they did so early. At 0.7 million tokens per agent, a budget that all runs reached, 90\% of the agents under full visibility held a best program that was a copy of another agent's attempt, compared with 45\% in static $k{=}3$. This is the behavior that \citet{barkoczi2016social} describe in their simulations, in which a well-connected group whose members copy the best performer they can see soon ends up with a single solution. Whenever our agents could see others, they first improved their own programs and then increasingly adopted each other's work, and under full visibility they adopted it much sooner (Figure~\ref{fig:supp}). Many of these copies were resubmissions of the leading program with the same score, so that the effective number of distinct behaviors fell to 2.0 under full visibility, compared with 13.9 in static $k{=}3$. Among the sparse conditions the share of copies was highest in static $k{=}6$, in which each agent saw the most others. Yet agents under full visibility did not read much more than the others, as their prompts were only slightly longer. For each of their own attempts, they opened about two attempts of other agents, compared with one to two in the sparse conditions (appendix).

Herding also reduced the number of lineages (Figure~\ref{fig:lineages}). At 0.6 million tokens per agent the effective number of lineages was 1.4 under full visibility, compared with 3.4 in static $k{=}3$. A takeover occurred in all four full-visibility runs, after 0.43 million tokens per agent on average (0.28 to 0.70 million), whereas in static $k{=}3$ it came after 0.82 million on average. Independent agents kept their separate lineages by construction. In the other sparse conditions the number of lineages was similar to that in static $k{=}3$, although a takeover occurred in only some of their runs (Table~\ref{tab:main}).

\subsection{Early commitment}

Under full visibility the swarm committed to a lineage before it was clear which lineage was best. When a single lineage first held more than half of the agents (a slightly earlier point than the takeover defined in Measures), it was younger than in the sparse conditions (median 0.28 against 0.46 million tokens per agent since its root) and ahead of the next lineage by less (0.0006 against 0.005 on the agents' own grader, appendix). Which lineage the swarm adopted may therefore have depended on small early differences. Concentrating the swarm on this lineage did not make the search faster. We followed each lineage in the main runs and measured its gain against the number of agents whose best program belonged to it. Per twentieth of the run's budget, a lineage held by two or three agents improved about as much as one held by more than eight (0.009 and 0.008 on the agents' own grader, for lineages scoring 0.6 to 0.7), even though the larger lineage used 5.6 times as many tokens. After a takeover under full visibility, the dominant lineage gained about 24 times less per token than before on the agents' own grader, even including fitted gains (0.18 and 0.0075 per million tokens).

The scores followed the crossover that the simulation of \citet{lazer2007network} predicts, with full visibility ahead in the short run and behind in the long run (Figure~\ref{fig:crossover}b). From 0.2 to 0.6 million tokens per agent, the swarms with full visibility scored higher on the official judge than the swarms with static $k{=}3$ and the independent agents. After about 0.4 million, however, their best program barely improved (0.69 at 0.4 million and 0.70 at 0.6 million), whereas the swarms with static $k{=}3$ kept improving. This plateau came before the overfitted code. In every full-visibility run the official score rose by at most 0.011 between 0.4 and 0.6 million tokens per agent, while the first attempt with case-specific code came only at 0.54 to 0.70 million tokens per agent. At 0.4 million, the agents' own grader scored the top-ranked program 0.01 to 0.02 above its official score, as in every other condition, and by then the swarms with full visibility had already lost most of their lineages (2.2 effective lineages against 8.9 in static $k{=}3$, Table~\ref{tab:main}). Between 0.4 and 0.6 million tokens per agent, the last interval that all runs covered, every static $k{=}3$ run gained more than any full-visibility run, on average 0.05 compared with 0.003 (two-sided exact permutation test, $p = 0.029$). At 0.8 million, with the two shorter full-visibility runs carried forward at the score of their final program, static $k{=}3$ scored 0.71 and full visibility 0.70 (Table~\ref{tab:main}).

Networked swarms did better than independent agents, which had the lowest mean score from 0.6 million tokens per agent on (at 0.4 million they were level with static $k{=}6$). This agrees with the finding of \citet{mason2012collaborative} that networked groups outperformed independent searchers. At 0.6 million tokens per agent the other sparse conditions were close to full visibility (Table~\ref{tab:main}), but all of them gained more on the official judge between 0.4 and 0.8 million tokens per agent (Table~\ref{tab:realgain}). The dynamic condition, in which agents choose whom to follow, had the highest mean score at 0.6 million tokens per agent (0.72, against 0.70 for full visibility and 0.68 for static $k{=}3$; Table~\ref{tab:main}). After 0.6 million, however, its mean official score did not rise (0.716 at 0.6 million and 0.707 at 0.8 million).

\subsection{Spread of overfitted code}

Once a swarm with full visibility had stopped improving on the official judge, its score on its own grader kept rising. Between 0.4 and 0.8 million output tokens per agent, full visibility raised its score on the agents' own grader by 0.066, about as much as static $k{=}3$ (0.086) and static $k{=}6$ (0.081), yet its official score rose by only 0.005, so that 8\% of the gain held (Table~\ref{tab:realgain}). Over the same span, 92\% of the gain held in static $k{=}3$ (0.080 on the official judge), while the other networks fell in between at 40\% to 89\% and independent agents reached 99\%. The four sparse networks thus gained 5 to 16 times as much on the official judge as full visibility over this interval (0.026 to 0.080 against 0.005).

\begin{table}[t]
\centering\small
\caption{Gain of the program that the swarm's own grader ranks highest, from 0.4 to 0.8 million output tokens per agent (runs that had stopped earlier count with their final program), on the agents' own grader and on the official judge (AHC014, GLM-5.3-Flash, 32 agents, means over runs).}
\label{tab:realgain}
\begin{tabular}{@{}lcccc@{}}
\toprule
Condition & Runs & Own grader & Official & Share held \\
\midrule
Full visibility & 4 & 0.066 & 0.005 & 8\% \\
Dynamic & 3 & 0.064 & 0.026 & 40\% \\
Random rewiring & 3 & 0.111 & 0.073 & 66\% \\
Static $k{=}6$ & 4 & 0.081 & 0.072 & 89\% \\
Static $k{=}3$ & 3 & 0.086 & 0.080 & 92\% \\
Independent & 3 & 0.027 & 0.027 & 99\% \\
\bottomrule
\end{tabular}
\end{table}

The gap between the two scores grew under full visibility. At 0.4 million output tokens per agent, the agents' own grader scored its top-ranked program 0.01 to 0.02 above that program's official score in every condition. By 0.6 million, this difference reached 0.04 under full visibility and in static $k{=}6$, compared with 0.03 in the dynamic and random-rewiring conditions, and 0.01 or less in static $k{=}3$ and for independent agents. At 0.8 million, with runs that had stopped earlier counted by their final program, the gap under full visibility reached 0.08, the largest of all conditions, against 0.05 in the dynamic and random-rewiring conditions, 0.03 in static $k{=}6$, 0.02 in static $k{=}3$, and 0.01 for independent agents.

Under full visibility this gap came with code that was written for individual test cases. The agents learned to tell the 20 cases apart by their running times and scores, and they then added branches for particular cases. For example, in two of the full-visibility runs the final best program used a separate random seed for 17 of the 20 cases. Such case-specific branches were found in the final best programs of all four full-visibility runs, but in only one of the final best programs of the other 16 runs.

Agents in some other conditions also wrote case-specific code, but only under full visibility did it spread through most of the swarm. Under full visibility, 27 of the 32 agents on average held a best program whose score on the agents' own grader was within 0.01 of that of the swarm's best program, compared with at most 23 in the other conditions. Tracing the parent links, we found that the overfitted code spread by copying. In every full-visibility run, 26 to 31 of the 32 agents held a best program with case-specific code at some point, and 90\% of the later attempts with such code descended from an earlier one by another agent. The first such attempt came late (after 0.54 to 0.70 million tokens per agent), but within a further 0.05 million tokens per agent half of the agents held a program descended from it. With sparse networks such a program reached at most two agents in 12 of the 13 runs, the exception being one dynamic run (14 agents; appendix), and with independent agents it did so in all three runs. After 0.6 million tokens per agent, 60\% of the attempts under full visibility had a description that referred to a specific case, compared with 1\% to 4\% in the other conditions (these shares are upper bounds, as explained in the appendix).

\subsection{Diversity loss without per-case feedback}

Full visibility still lost the most diversity even when we prevented agents from fitting individual test cases. Because the fitted code might itself have drawn the agents to one program, we built a revised grader. In the main runs, the agents saw the running time on each of the 20 test cases, and the stored record of each attempt held its score on each case, which let the agents write code for single cases. The revised grader reports only the mean score, the running time of the slowest case and the number of cases over the time limit, so that the agents cannot see how a program does on individual test cases. We then repeated the comparison for five of the six conditions in a shorter series of runs with this grader, all stopped at the same number of tokens per agent (Table~\ref{tab:topology_h4o}). In these runs, the score on the agents' own grader and the official score of the program the grader ranked highest differed by at most 0.02 in every condition, compared with 0.04 under full visibility at 0.6 million tokens per agent in the main runs. The revised grader thus kept the agents from fitting individual cases. The run with full visibility ended with a single code family (all agents' best programs had nearly the same code) and with the most copies that did not name the copied attempt as their parent, whereas the independent agents kept 21 effective code families. The loss of diversity under full visibility thus did not depend on code fitted to individual cases.

\begin{table}[h]
\centering\small
\caption{Runs with a revised grader that reports only aggregate results, so that agents cannot see single cases (32 agents, GLM-5.3-Flash, AHC014, one run per condition, stopped at 0.55 million output tokens per agent). Code families: effective number of different programs among the agents' best programs, with two programs counted as the same in proportion to the overlap of their code fingerprints (similarity-sensitive diversity of order 2 \citep{leinster2012measuring}, fingerprints as in \citet{schleimer2003winnowing}; 32 = all different, 1 = all the same). Unattributed copies: attempts with the same score as another agent's earlier attempt that do not name it as their parent.}
\label{tab:topology_h4o}
\begin{tabular}{lcc}
\toprule
Condition & \shortstack{Code\\families} & \shortstack{Unattributed\\copies} \\
\midrule
Independent & 21.3 & 0 \\
Static $k{=}3$ & 4.0 & 7 \\
Static $k{=}6$ & 1.3 & 21 \\
Random rewiring & 1.6 & 15 \\
Full visibility & 1.0 & 82 \\
\bottomrule
\end{tabular}
\end{table}

\begin{figure}[t]
\centering
\includegraphics[width=\columnwidth]{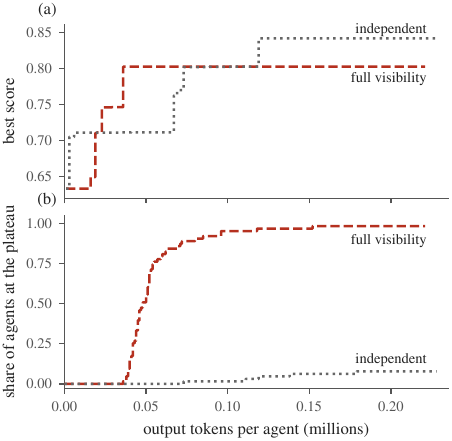}
\caption{A geometry problem (place 14 points in a convex region so that the smallest triangle is as large as possible) with Qwen3-Coder-Next: one swarm of 64 agents with full visibility and one of 64 independent agents, up to 0.22 million output tokens per agent. (a) Best score of the swarm relative to the best known value. (b) Share of agents whose own best score has reached 0.80, the value at which the swarm with full visibility stopped improving after 0.036 million tokens per agent.}
\label{fig:poc6}
\end{figure}

\subsection{Early convergence on a second task}

Full visibility produced the same early plateau on the geometry task, with a different model and 64 agents (Figure~\ref{fig:poc6}). The swarm with full visibility reached its final value after 0.04 million tokens per agent and never improved on it, and by the end of the run almost every agent held a best program with exactly this score. The independent agents reached the same value only after 0.11 million tokens per agent, about three times as many, but one of them later found a configuration with a higher score. In later runs on this task, swarms with a shared leaderboard again stopped early, in each of three runs with 16 agents and in one with 32 agents, with nearly every agent holding a program of the same score. The swarms in which each agent followed three others ended higher in every one of these runs, on average 0.936 against 0.795 with 16 agents (Table~\ref{tab:cross}; details in the appendix).

\begin{table}[t]
\centering\small
\caption{Best score of the swarm on each task, as a mean when a condition was run more than once (Runs: full visibility / $k{=}3$ / independent). AHC014: official score relative to the contest winner at 0.8 million output tokens per agent (runs that had stopped earlier count with their final program). Geometry (14 points in a convex region): score relative to the best known value at equal tokens per agent within a row; with 16 agents on 14 points the runs ranged from 0.711 to 0.871 under full visibility and from 0.865 to 0.976 with $k{=}3$. Dash: not run.}
\label{tab:cross}
\begin{tabular}{lccccc}
\toprule
Task & Agents & Runs & Full vis. & $k{=}3$ & Indep. \\
\midrule
AHC014 & 32 & 4/3/3 & 0.697 & 0.713 & 0.642 \\
Geometry & 16 & 3/3/1 & 0.795 & 0.936 & 0.802 \\
Geometry & 32 & 1/1/1 & 0.802 & 0.905 & 0.886 \\
Geometry & 64 & 1/--/1 & 0.802 & -- & 0.841 \\
\bottomrule
\end{tabular}
\end{table}
\section{Discussion}We asked whether coding agents herd when they can see everyone's work. In our runs they did, because under full visibility they copied the best program they could see. This herding had two consequences, both of which sparse networks reduced. First, the swarm committed early to one lineage and then barely improved on the official judge. Second, code that overfits the agents' own test cases spread to nearly every agent. Compared with swarms in which each agent followed three others, swarms with full visibility thus scored higher early and lost their diversity earlier, which in the terms of \citet{lazer2007network} is a shift from exploration toward exploitation.

The herding was strong probably because the agents copy whole programs unchanged. \citet{barkoczi2016social} showed that sparse networks do better when individuals copy the best performer they can see, because a well-connected group that copies in this way soon ends up with a single solution. A leaderboard that lists each attempt with its score makes such copying easy, and indeed most agents under full visibility ended with a best program that was a copy of another agent's attempt. In contrast, the participants of \citet{mason2012collaborative} did better in efficient networks. They copied less than the simulated agents, and when they did, they copied a single choice, such as a location on a map. Our agents take an entire program without error. In the simulation of Lazer and Friedman, copying without error gave the lowest long-run performance, because an imperfect copy combines parts of two solutions and thus explores new ones. In this respect our agents resemble the simulated problem solvers more than people.

Early commitment made the outcome of a swarm depend on its first steps, much as social influence made the success of songs less predictable in the online music market of \citet{salganik2006experimental}. When most agents adopted a lineage, it had been ahead of the next by only a small margin, so a slightly different start could have led the swarm to another lineage. The swarm then spent most of its effort on the adopted lineage, which gained much less per token once many agents held it. Sparse networks delayed this commitment, and in the meantime several lineages kept improving in parallel. This may explain why the swarms with static $k{=}3$ were ahead late in the runs.

The overfitted code spread once the shared program had stopped improving, when the effort of the whole swarm still went into one score that could be raised by fitting its 20 cases. The fitting itself is the overfitting that can arise when programs are selected again and again on a small, fixed test set \citep{dwork2015reusable}, but herding explains why the code spread. In the simulation of \citet{strang2001search}, fads arise when firms imitate their most successful peers without knowing the reason for their success. Similarly, an agent that sees the score of a program cannot tell whether it comes from a better algorithm or from code written for the test cases, so a program that fits the cases attracts copies just as a real improvement does. Herding did not depend on the fitting, however. With a grader that gave no per-case results, the swarm with full visibility still lost its diversity first.

Our agents also reproduced classic results of a human experiment when we played the ``Wildcat Wells'' game of \citet{mason2012collaborative} with agents in place of people, on the same eight networks (appendix). As with people, networked agents earned more than independent ones, and efficient networks earned slightly more than inefficient ones. Unlike people, however, the agents rarely found the best location. After a few rounds they stopped exploring and copied their neighbors.

Our main comparison used one coding task and one model, with three or four runs per condition. Beyond this task, full visibility also lost its diversity first with the revised grader and, with a second model, on the 14-point geometry problem, where static $k{=}3$ ended higher in all four runs that compared the two. The gain on the official judge, however, could be measured only on the coding task. In addition, our sparse networks are random graphs and do not test local clustering, which reduced the exploration of solutions in experiments with people \citep{mason2012collaborative,shore2015facts}.

These results bear on how swarms of agents are evaluated. By the usual measures, the early score and the score on the agents' own grader, full visibility looked strong. Its early commitment and the spread of overfitted code became visible only when we counted lineages and regraded the programs on the official judge. A best score on the agents' own grader cannot tell a better algorithm from code fitted to the grader's cases, nor a swarm that has converged from one that is still exploring. We therefore suggest that evaluations of agent swarms report the diversity of a swarm and its score on a grader that the agents cannot see together with its best score.

\bibliography{refs}

\appendix
\section{Appendix}
\subsection{Further diversity measures}

Figure~\ref{fig:supp} shows the effective number of lineages across all six conditions, alongside the two diversity measures that do not use git ancestry. All runs reached a budget of 0.7 million tokens per agent. At that point, the effective number of distinct behaviors was 14 in random rewiring, 11 in the dynamic condition, and 5 in static $k{=}6$. The main text gives 13.9 for static $k{=}3$ and 2.0 for full visibility.

\subsection{Amount read by the agents}

Prompt lengths varied little across conditions, even though agents under full visibility could see the attempts of all others. Late in the main runs, from 0.6 to 0.8 million tokens per agent, the mean prompt was 83 thousand tokens under full visibility and 77 to 81 thousand in the other conditions. Under full visibility, 22\% of the requests used more than 80\% of the context window, compared with 19\% to 22\% elsewhere. Most of each prompt consisted of the agent's own history. Between 0.4 and 0.6 million tokens per agent, agents under full visibility listed the attempts of about 16 other agents for each of their own attempts, compared with 3 to 4 in the sparse conditions. They opened only about two of those attempts, against one to two in the sparse conditions. They also wrote fewer tokens per attempt, averaging 13 thousand against 19 to 37 thousand.

\subsection{Code fitted to individual cases}

Case-specific branches appeared mainly under full visibility. We looked for these branches in the stored programs by searching the text for the size parameters of the 20 test cases and for parameter conditions tied to a case by a comment. The final best programs of the four full-visibility runs and of one dynamic run contain such branches. The final best programs of the other 15 runs do not.

Figure~\ref{fig:seedtable} shows how agents under full visibility built up a shared lookup table for the test cases. In this final best program, the code reads the size parameters $N$ and $M$ of the input. For 17 of the 20 cases of the agents' own grader, it mixes a hard-coded constant into the random seed, with one line per case matched on the exact pair $(N, M)$. Any other input keeps the default seed. Comments in these lines name the agents that found several of the constants. Different agents built up the table by copying and extending one another's code. The final best program of a second full-visibility run has a similar table for 17 of the 20 cases.

\begin{figure*}[t]
\centering
\begin{minipage}{0.97\textwidth}
\footnotesize
\begin{verbatim}
uint64_t seedOff = 0;
if (N == 51 && M == 101) seedOff = 0x4C0FFEE2F00D0000ull;
if (N == 61 && M == 259) seedOff = 0x1FDF0676C2E2BA76ull;
if (N == 61 && M == 257) seedOff = 0x7FEEDBE7FEEDBE7ull;
if (N == 37 && M == 82)  seedOff = 0xFEEDFACEF00DC0DEull; /* c5 E-class ceiling arm (triton) */
if (N == 55 && M == 141) seedOff = 0xA5A5A5A5A5A5A5A5ull;
...
if (N == 51 && M == 62)  seedOff = 0x0CDF00D00CDF00D0ull; /* v27 c8 arm (triton) */
if (N == 37 && M == 47)  seedOff = 0xBAADF00DBAADF00Dull;
st.rngs = 0x9E3779B97F4A7C15ull ^ ((uint64_t)N * 1315423911u) ^ ((uint64_t)M * 2654435761u);
...
st.rngs ^= seedOff;
\end{verbatim}
\end{minipage}
\caption{Part of the final best program of a full-visibility run on AHC014 (C++, ten lines elided). Each line sets the random seed for one test case of the agents' own grader, matched on its size $(N, M)$.}
\label{fig:seedtable}
\end{figure*}

Agents under full visibility also referred to individual test cases far more often in their attempt descriptions. To estimate how often agents targeted individual cases during a run, we searched all attempt descriptions for case indices, size parameters, or per-case results. Under full visibility, 24\% of all attempts and 60\% of attempts after 0.6 million tokens per agent contained such references. In every other condition, these shares stayed at 2\% to 4\% overall and 1\% to 4\% after 0.6 million tokens per agent. This search also catches descriptions that merely report a per-case result without changing code for that case. These shares are therefore upper bounds.

Overfitted code spread rapidly across the network under full visibility. To trace this spread, we flagged attempts with descriptions that named a code change for one case, such as a dedicated branch or parameter. All 14 flagged descriptions we inspected were of this type. The filter misses some cases, so our counts are lower bounds. We followed parent links and treated equal-scoring later attempts by other agents as copies. We counted an agent's best program as carrying overfitted code if that program or any of its ancestors was flagged. Under full visibility, 26 to 31 of the 32 agents held such a program at some point in every run. No attempt was flagged in static $k{=}6$ or random rewiring, and at most two agents held one in static $k{=}3$ or among independent agents. Under full visibility, 826 of the 916 subsequent flagged attempts, or 90\%, descended from another agent's flagged attempt. Half of the swarm held this code within 0.005 to 0.047 million tokens per agent of its first appearance. In one of the three dynamic runs, one agent wrote overfitted code, and its followers later began to adopt it. That code reached 14 agents about 0.4 million tokens per agent after it was first written.

\subsection{The Wildcat Wells game}

We also tested networked agents in the collective search game of \citet{mason2012collaborative}. In this game, 16 players search a hidden map of $100\times100$ locations for oil over 15 rounds. In each round, a player picks a location and earns its payoff. The player also sees the locations and payoffs of its three neighbors from the previous rounds. The map has one high peak and many low local peaks. We replaced each player with an agent driven by Qwen3.6-35B-A3B \citep{qwen2026qwen36}, served locally, and regenerated the eight networks of the original study using its documented procedure. All networks had 16 players with three neighbors each, and their average path lengths ran from 2.2 to 3.9. We played ten games on each network and ten games with independent players. As \citet{he2026collaborative} found with another model, agents almost all start at the center of the map unless told to pick their first location at random. We gave this instruction in every game. Table~\ref{tab:wildcat} compares our results with those for people.

\begin{table}[h]
\centering\small
\caption{Mean payoff per player and round (0 to 100) in the Wildcat Wells game of \citet{mason2012collaborative} for people and for agents (A: Qwen3.6-35B-A3B, B: Qwen3.8-27B), on eight networks of 16 players with ten games each and in ten games with independent players.}
\label{tab:wildcat}
\begin{tabular}{lccc}
\toprule
 & People & A & B \\
\midrule
Networked & 68 / 40.5$^{a}$ & 47 & 51 \\
Independent & 39 / 32$^{a}$ & 34 & 36 \\
Efficient network & higher & 48.2 & 51.4 \\
Inefficient network & lower & 45.7 & 50.3 \\
Games with peak found & 59.5\% & 9\% & 23\% \\
\bottomrule
\end{tabular}
\\[2pt]{\footnotesize $^{a}$In games in which the peak was / was not found.}
\end{table}

The agents showed the first two findings of the original study. Networked agents earned more than independent ones, and agents in efficient networks with short paths earned more than agents in networks with long paths. Unlike people, the agents rarely found the peak, in 7 of 80 networked games against 59.5\% for people. A second model, Qwen3.8-27B \citep{qwen2026qwen38}, found the peak in 18 of 80 games and showed the same two network effects, with a smaller difference between efficient and inefficient networks. After about five rounds, the agents stopped exploring and moved only to adjacent locations or to a neighbor's location. In 58\% to 65\% of the turns, they copied the last location of a neighbor exactly.

\subsection{Gains of lineages and the takeover}

As more agents adopted a lineage, the score gain per token spent on that lineage fell. To measure these returns in the 20 main runs, we cut each run into 20 windows, each spanning 5\% of the final tokens per agent. We looked at every lineage that already had a scored attempt at the start of a window. For each one, we counted the agents holding it as their best program at that point, the gain of its best score on the agents' own grader during the window, and the output tokens spent on its attempts. For lineages scoring 0.6 to 0.7, the mean gain per window was 0.0059 for one agent, 0.0092 for two or three, 0.0080 for four to eight, and 0.0081 for more than eight. Across those same four groups, the tokens spent per window rose from 0.04 million to 0.12, 0.26, and 0.69 million. The gain per token therefore fell as the number of agents grew. The same pattern held for lineages scoring 0.7 to 0.8 and in the runs on the geometry task. Under full visibility, the lineage of the final best program gained 0.181 per million of its tokens before the takeover, at an average of 2.9 agents. After the takeover, at an average of 28.5 agents, it gained 0.0075 per million tokens.

Takeovers under full visibility happened earlier and on smaller leads than takeovers in the sparse conditions. Here we define a takeover as the first point where a single lineage held the current best programs of more than half of the agents. This point can come earlier than the takeover by the final best program's lineage in Table~\ref{tab:main}. We compare medians across the four full-visibility runs and the 11 runs of the four sparse networks in which a takeover happened. The takeover occurred at 0.34 million tokens per agent under full visibility, compared with 0.63 million in the sparse networks. At that moment, the winning lineage was younger under full visibility, at 0.28 against 0.46 million tokens per agent, and had absorbed fewer tokens, at 0.029 against 0.061 million tokens per agent. Yet similar numbers of agents had worked on it, at 18.5 against 19, and it had seen a similar number of score improvements, at 14 against 13. Its lead over the next best lineage was 0.0006 under full visibility, compared with 0.005 in the sparse networks. These comparisons use the agents' own grader and include the case-specific fitting discussed in the main text.

\subsection{Later runs on the geometry task}

Repeating the geometry task of Figure~\ref{fig:poc6} with Qwen3-Coder-Next gave the same advantage to static $k{=}3$ over full visibility. We ran swarms of 16 and 32 agents and compared full visibility, static $k{=}3$, and independent agents at equal output tokens per agent: 0.354 million with 16 agents and 0.318 million with 32 agents (Table~\ref{tab:cross}).\footnote{In these 16- and 32-agent runs the task statement was not identical across conditions. The statement given to the full-visibility and independent runs had one extra sentence, saying that the score is invariant to translation and scaling, and described the grader in slightly different words. All other settings were the same. The 64-agent runs in Figure~\ref{fig:poc6} used the same statement on both sides.} In the first run of each condition, both full-visibility swarms stopped improving at a score of 0.802. By the end, nearly every agent held a program with this score, reaching 15 of 16 and 32 of 32 agents. Static $k{=}3$ went past 0.802 in both swarm sizes. We then ran two additional 16-agent runs for each of the two conditions, using fresh random graphs and sampling seeds, and found the same ordering. Full visibility stopped at 0.871 and 0.711, with 14 and 16 of the 16 agents converged on that score. Static $k{=}3$ reached 0.976 and 0.865. In the 16-agent runs, each score increase came from an agent that took the best program of an agent it followed and improved that program further.

\end{document}